\documentclass[aps,prd,reprint,onecolumn,11pt,superscriptaddress,amsmath,amssymb]{revtex4-2}
\pdfoutput=1

\usepackage[utf8]{inputenc}
\usepackage[T1]{fontenc}

\usepackage{graphicx}
\graphicspath{{./}{./fig/}}
\usepackage{xcolor}
\usepackage[verbose,hypertexnames=false]{hyperref}

\newcommand{\beqn}{\begin{eqnarray}}
\newcommand{\eeqn}{\end{eqnarray}}
\newcommand{\beqs}{\begin{subequations}}
\newcommand{\eeqs}{\end{subequations}\\[-2mm]\noindent}

\newcommand{\citen}[1]{\citenum{#1}}

\renewcommand{\Re}{\mathop{\mathrm{Re}}}

\newcommand{\changeq}[3]{{\color{red} \ifmmode\text{\sout{\ensuremath{#1}}}\else\sout{#1}\fi}{\color[rgb]{0.56,0.0,1.0} #2}{\color{blue}[#3]}}

\begin{document}

\title{Instanton effects and phase structure of a 1+1 dimensional two-component lattice Abelian Higgs model with fractional charges}

\author{M. N. Chernodub}
\email{maxim.chernodub@univ-tours.fr}
\affiliation{Institut Denis Poisson, CNRS UMR 7013, Universit\'e de Tours, Universit\'e d'Orl\'eans, Parc de Grandmont, Tours, 37200, France}

\author{N. V. Gerasimeniuk}
\email{gerasimenyuk.nv@dvfu.ru}
\affiliation{Pacific Quantum Center, Far Eastern Federal University, 690922 Vladivostok, Russia}

\author{V. A. Goy}
\email{vovagoy@gmail.com}
\affiliation{Pacific Quantum Center, Far Eastern Federal University, 690922 Vladivostok, Russia}
\affiliation{Institute of Automation and Control Processes, Far Eastern Branch, Russian Academy of Science, 5 Radio Str., Vladivostok 690041, Russia}

\author{A. V. Molochkov}
\email{molochkov.alexander@gmail.com}
\affiliation{Institut Denis Poisson, CNRS UMR 7013, Universit\'e de Tours, Universit\'e d'Orl\'eans, Parc de Grandmont, Tours, 37200, France}
\affiliation{Beijing Institute of Mathematical Sciences and Applications, Tsinghua University, 101408, Beijing, China}
\affiliation{Pacific Quantum Center, Far Eastern Federal University, 690922 Vladivostok, Russia}

\begin{abstract}
Using hybrid Monte Carlo simulations, we study the phase structure of the $1+1$ dimensional lattice Abelian Higgs model with a non-compact gauge field coupled to two complex scalar fields that carry unequal electric charges. We identify a Coulomb-like regime and Higgs-like regimes in the phase diagram. We find that near transition lines, the peaks in the histograms of the temporal holonomy can be used to determine the dominant flux quanta of instantons.
\end{abstract}

\maketitle

\section{Introduction}
TGauge theories in $1+1$ dimensions are considerably simpler compared to their higher-dimensional counterparts. For example, a massless photon possesses no physical degrees of freedom in $1+1$ dimensions, implying the absence of photon radiation. Still, the electric field $E$ has a physical sense, leading to a confining linear Coulomb force between electric charges. The Lagrangian that describes the interaction of the photons $A^\mu$ and external electric charges,
\begin{align}
	{\mathcal L}_{\rm ph} = - \frac{1}{4} F_{\mu\nu} F^{\mu\nu} - A_\mu j^\mu\,,
    \label{eq_L_ph}
\end{align}
leads, in one spatial dimension, to the following pair of the Maxwell equations:
\begin{align}
	\frac{\partial E}{\partial x} = \rho\,, 
    \qquad
	\frac{\partial E}{\partial t} = - j\,,
    \label{eq_Maxwell}
\end{align}
where $\rho$ and $j$ are, respectively, the charge density and the current density that compose the 2-current $j^\mu = (\rho, j)$ of the external charges. For an external static pair of charge $+Q$ and anti-charge $-Q$ separated by the distance $R$, the density is $\rho(x) = Q\delta(x) - Q\delta(x-R)$, while the current is vanishing, $j = 0$. The solution of the Maxwell equations~\eqref{eq_Maxwell} then gives a non-vanishing electric field $E = Q$ in the space between the charges, $0 < x< R$, while the field is zero elsewhere, $E = 0$. This solution produces the electrostatic potential,
\begin{align}
    V_{\rm ph}(R) = \frac{1}{2} \int d x \, E^2(x)\,,
    \label{eq_V_sigma_0}
\end{align}
implying that the photon interaction in $1+1$ dimensions leads to a linearly confining potential between the static charges, 
\begin{align}
    V_Q(R) = \sigma_Q R\,, 
    \label{eq_V_sigma}
\end{align}
with the photonic ``string tension'' $\sigma_Q = Q^2/2$. Notice that in one spatial dimension, the electric charge has a dimension of mass. 

The physical picture behind the potential~\eqref{eq_V_sigma_0} is clear: an electric flux emanating from a charge $+Q$ has no choice but to squeeze into a ``string'' along the single spatial dimension due to the Gauss law. The string terminates on the anti-charge $-Q$. Since this string has a constant energy density, it leads to a confining linear potential between the components of the charge--anti-charge pair~\eqref{eq_V_sigma}. 

If one couples the non-compact gauge field to a charged scalar field $\phi$, then the picture changes. The system now is described by the Abelian Higgs model (AHM),
\begin{align}
	{\mathcal L}_{{\rm AHM}_1} = - \frac{1}{4} F_{\mu\nu} F^{\mu\nu} 
    + \bigl|(\partial_\mu + i q A_\mu) \phi\bigr|^2 - m^2 |\phi|^2 - \frac{\lambda}{2} |\phi|^4
    - A_\mu j^\mu \,,
    \label{eq_L_one_scalar}
\end{align}
where $m^2$ and $\lambda$ are the parameters of the Higgs potential and $q$ is the charge of the dynamical scalar particle. The Minkowski index contraction is silently implemented. 

The standard description of the phase diagram of the $(1+1)$ AHM with a single complex scalar field is that it possesses a Coulomb-like regime and a Higgs-like regime that belong, in fact, to a single gapped (massive) phase~\cite{Coleman1985, Chanda2024}. The physical photon absorbs the phase $\varphi$ of the scalar field, $\phi = |\phi| e^{i \varphi}$ via the Higgs mechanism, $A_\mu \to A_\mu^{\rm phys} = A_\mu - (1/q) \partial_\mu \varphi$, and acquires a physical component from the phase of the scalar field. Consequently, the vector particle may get a non-zero mass $m_A \neq 0$ in the whole space of couplings. 

In a discretized Hamiltonian formulation of the model, the lattice simulations reveal a line of first-order transitions at a sufficiently weak quartic self-coupling~$\lambda$. The line separates Higgs-like and Coulomb-like regimes that belong to the single phase: the transition line terminates at a critical endpoint, above which the two regimes are smoothly connected by a crossover~\cite{Chanda2022}. The existence of a single phase with analytically connected regions is a generic feature of Abelian Higgs models with fundamental matter~\cite{Fradkin:1978dv}.

The presence of the scalar field {\it can} lead to a screening of photon-mediated interactions. As the distance $R$ between the external $Q$ and $-Q$ charges increases, the linear string potential~\eqref{eq_V_sigma} rises, and the vacuum can create pairs of dynamical $q$ and $-q$ charges. These pairs can potentially break the string by producing a pair of electrically neutral pairs composed of the original static charges $\pm Q$ and the dynamically created $\pm q$ charges. However, the precise large-distance interaction between the constituents of the static charge--anti-charge pair $(Q,-Q)$ depends on the integer-ness of the ratio of the probe charge $Q$ and the charge $q$ of the dynamical scalar field. 

If the ratio between the test charges $Q$ and the dynamical charges $q$ is integer, $Q/q\in\mathbb{Z}$, then the external probes can be completely screened via the string breaking by dynamical matter forming two pairs of neutral bound states, $(Q, -nq)$ and $(-Q,nq)$. As the distance between the charges increases, the energy of the string rises, and it is energetically favorable for the vacuum to create $n$ pairs of dynamical charges $(q,-q)$. Each test charge $Q$ is then screened by $n$ dynamical anti-charges $-q$, while the $n$ created charges $q$ screen the remaining $-Q$ test charge. The string breaking phenomenon is reflected in the screening of the linear potential~\eqref{eq_V_sigma} that gets the Yukawa-like form:
\begin{align}
    V_{{\rm AHM}_1}(R) = \frac{Q^2}{2m_A} \, \left(1 - e^{-m_A\,R}\right)\,, \qquad\ [Q/q \in {\mathbb Z}]\,.
    \label{eq_screened_integer}
\end{align}
The potential~\eqref{eq_screened_integer} restores the linear confining interaction at short distances between the test particles, $R m_A \ll 1$ due to the presence of the string unperturbed by the creation of pairs of the dynamical particles. However, the pair creation at large distances, $R m_A \gg 1$, flattens the potential~\eqref{eq_screened_integer}, thus making the force between the test charges, $F = - \partial V/\partial R$, vanishing. 

Despite the presence of the screening effects, the fractional test charges with a non-integer ratio $Q/q \notin \mathbb{Z}$ remain still linearly confined. Remarkable, this residual confinement also takes place even in the Higgs-like regime of the phase diagram, where the mass of the photon is large~\cite{RabyUkawa1978, schaposnik1978pseudoparticles, BrydgesFrohlichSeiler1979}. The semiclassical mechanism behind this residual confinement is topological: in the field configurations, the winding of the scalar phase produces a finite-action vortex of a flux $2\pi k/q$, where $k\in\mathbb{Z}$ is the vortex winding number. These vortices are instantons in $1+1$ dimensions, with their world trajectories being points rather than lines\cite{Abrikosov1957, NielsenOlesen1973}.

The vortices contribute to a Wilson loop that inserts the $(Q,-Q)$ test pair on the closed world trajectory $\mathcal{C}$,
\begin{align}
    W(\mathcal{C}) = \Re\left[\exp\left(i Q \oint_\mathcal{C} A_\mu d x_\mu\right)\right] 
    = \Re\left[\exp\left(2 \pi i \chi \frac{Q}{q} \right)\right]\,,
    \label{eq_Wilson_loop}
\end{align}
where
\begin{align}
    \chi(\mathcal{C}) = \frac{q}{2\pi} \int_{\mathcal{A}} \varepsilon_{\mu\nu} F_{\mu\nu} d x_\mu = \frac{q}{2\pi}\oint_{\mathcal{C}} A_\mu d x_\mu \equiv \frac{q \Phi}{2\pi} \,, 
    \qquad
    \Phi = \int_{\mathcal{A}} \mathrm{d}^2x\,F_{01}\,,
    \label{eq_winding} 
\end{align}
counts the contributions $\chi = k$ produced by the total winding number $k$ of the vortices that appear in the area $\mathcal A$ enclosed by the closed contour ${\mathcal C} = \partial {\mathcal A}$. In Eq.~\eqref{eq_winding}, the quantity $\Phi$ has a sense of the magnetic flux ``piercing'' the surface spanned on the countour $\mathcal C$.

The expectation value of the Wilson loop on a rectangular loop ${\mathcal C} = R \times L$ with $L \gg R$ gives the potential of the $(Q,-Q)$ pair, $W(R \times L) \propto  \exp[ - L V_{Q,q}(R)]$ as a function of the size of the pair $R$. In a dilute gas of vortices and anti-vortices, their contributions give the following leading string tension for the asymptotic, large-distance linear potential~\eqref{eq_V_sigma}:
\begin{align}
    \sigma_{Q,q} \simeq 2\zeta \left[1-\cos\!\left(\frac{2\pi Q}{q}\right)\right],
    \label{eq_sigma_Q}
\end{align}
where $\zeta$ is the fugacity per unit Euclidean area for each sign of the winding~\cite{CallanDashenGross1977, Coleman1985}. The fugacity $\zeta$ is proportional to the density of the vortices. In a deep Higgs-like regime, the density of the vortices is very low, and the string tension~\eqref{eq_sigma_Q} is exponentially small. Notice that the string tension~\eqref{eq_sigma_Q} is periodic in terms of the charge of the test particle $Q$. A related periodicity also appears near Coulomb-Higgs criticality in $(2+1)$ dimensions~\cite{Metlitski2008}.

A multi-scalar model is a straightforward generalization of the Abelian model that possesses only one scalar field~\eqref{eq_L_one_scalar}:
\begin{align}
	{\mathcal L}_{{\rm AHM}_N} = - \frac{1}{4} F_{\mu\nu} F^{\mu\nu} 
    {+} \sum_{\ell = 1}^{N} \biggl[\bigl|(\partial_\mu + i q_\ell A_\mu) \phi^{(\ell)}\bigr|^2 {-} m^2_\ell |\phi^{(\ell)}|^2 {-} \frac{\lambda_\ell}{2} \big|\phi^{(\ell)}\big|^4 \biggr]
    - A_\mu j^\mu \,,
    \label{eq_L_two_scalars}
\end{align}
where $m^2_\ell$ and $\lambda_\ell$ are the parameters of the Higgs potentials pertinent to the scalar field $\phi^{(\ell)}$ and $q_\ell$ are the corresponding electrical charges, with $ \ell = 1, \dots N$.


The model of a single {\it compact} Abelian gauge field coupled to two scalar fields of unequal charges has been suggested to describe features in high-temperature superconductivity~\cite{baskaran1988gauge, nagaosa2000confinement}. In three Euclidean dimensions, corresponding to a $(2+1)$ dimensional Minkowski model, this model has been studied in compact lattice formulations in the London limit, where the scalar field described singly charged ``holons'' and doubly charged ``spinon'' pairs~\cite{Chernodub:2005ts, Bock:2007vx}. At moderately strong gauge coupling, two continuous transition lines that mark transitions between condensation of distinct scalar fields merge along a line of a common first-order phase transition. 

These models can be generalized to a higher number of fields. The three-dimensional noncompact model with $N$ equally charged scalars and global $SU(N)$ symmetry exhibits Coulomb, Higgs, and molecular phases~\cite{Bonati2021Noncompact}. The molecular phase obeys unusual properties: in this phase, a gauge-invariant scalar bilinear field exhibits ordering while the gauge-field correlations remain long-ranged. In two Euclidean dimensions, the compact $SU(N)$-symmetric model with equally charged scalars exhibits $\mathbb{C}P^{N-1}$ scaling in the continuum limit~\cite{Bonati2020TwoDimensional}. Lattice simulations of a two-species theory at the topological angle $\theta = \pi$ have also identified a gapless regime in the $SU(2)_1$ Wess-Zumino-Witten universality class~\cite{Sulejmanpasic2020SpinChains} (see also Refs.~[\citen{Gattringer2015, Komargodski2019}] and earlier studies~[\citen{QuinnWeinstein1978, BardakciRabinovici1979, BrydgesFrohlichSeiler1979, BalabanEtAl1984}]).

The scalar models with one charge carrier possess simple topological excitations that carry elementary winding numbers~\cite{Abrikosov1957, NielsenOlesen1973}. In models with several species of charged particles, the electric charge of species determines a more complicated relation between the phase windings and gauge flux carried by the topological defects. Such defects emerge in two-gap superconductors, and mixtures of condensates with unequal, commensurate electric charges lead to the emergence of fractional-flux vortices~\cite{babaev2002vortices, garaud2014topological}. 

The physics of systems with single and multiple dynamical fields can also potentially be probed in ultracold atom experiments in optical lattices that provide a tunable platform for realizing Abelian lattice gauge theories and probing their real-time dynamics~\cite{halimeh2025cold}. An Abelian model with the single matter field can be used to manipulate the topological angle $\theta$ that controls the confinement of particle-antiparticle pairs~\cite{zhang2025observation}. Furthermore, cold-atom simulators can be used to study collisions of elementary particles and their bound states~\cite{su2024cold}. The prospect of extending quantum simulations to several dynamical matter species further motivates our study of the phase diagram and external-charge screening in the Abelian Higgs models in one spatial dimension. 

Below, we present the results of numerical simulations of the lattice models in one spatial dimension with one and two scalar fields, reveal their phase diagrams, and discuss the phase winding properties related to the presence of instantons in both models. We first discuss the lattice setup in Section~\ref{sec_lattice_setup}, examine the phase structure of the scalar models in Section~\ref{sec_phase_structure} and proceed to the discussion of the topological windings in Section~\ref{sec_phase_windings}. Our conclusions are presented in the last section.

\section{Lattice setup}
\label{sec_lattice_setup}

We study numerically an Abelian Higgs model with a non-compact gauge field $A_\mu$ coupled to one as well as to two scalar fields $\phi^{(\ell)}$ that generally carry unequal electric charges $q_\ell$ with $\ell = 1,2$. After a Wick rotation to the Euclidean spacetime, the discretized action of the $N=2$ model~\eqref{eq_L_two_scalars} gets the following form: 
\begin{align}
S = S_G + S_K + S_{V}\,,
\label{eq_S_total}
\end{align}
where 
\begin{align}
S_{G} = \frac{\beta}{2} \sum_x \theta_{x,12}^2\,,
\label{eq_S_gauge} 
\end{align}
is the action of the lattice gauge field $\theta_{x,\mu} = a A_\mu(x) \in \mathbb{R}$, where $a$ is the lattice spacing. The gauge field is defined at the lattice links $\{x,\mu\}$ and enters the gauge action~\eqref{eq_S_gauge} via the gauge-invariant plaquette $\theta_{x,\mu\nu} = \theta_{x,\mu} + \theta_{x+\mu,\nu} - \theta_{x+\nu,\mu} - \theta_{x,\nu}$.

The gauge field interacts with $N$ complex scalar fields, $\phi_x^{(\ell)} \in \mathbb{C}$ that are defined on the sites of the lattice. The interaction has a minimal form and enters via the kinetic scalar terms,
\begin{align}
S_{K}  = \sum_x \sum_{\mu = 1}^2 \sum_{\ell = 1}^2 \Bigl|\phi_x^{(\ell)} - e^{i q_\ell\theta_{x,\mu}} \phi_{x+\hat \mu}^{(\ell)} \Bigr|^2\,.
\label{eq_S_kinetic}
\end{align}
The mass term and the self-interaction term of the scalar field is given by the last contribution to the action,
\begin{align}
S_{V}  = \sum_x \sum_{\ell = 1}^2  \Bigl(- \kappa_\ell \big|\phi_{x}^{(\ell)}\big|^2 + \lambda_\ell \big|\phi_{x}^{(\ell)}\big|^4 \Bigr)\,,
\label{eq_S_potential}
\end{align}
where $\lambda_\ell$ are the bare parameters of self-interaction and $\kappa_\ell$ are the quadratic scalar couplings of the field $\phi^{(\ell)}$. In our paper, we consider the model with a single scalar field ($N=1$) and two scalar fields ($N=2$). 

The model~\eqref{eq_S_total} possesses a non-compact $U(1)$ gauge symmetry,
\begin{align}
U(1): \qquad 
\left\{
\begin{array}{rcl}
\phi_{x}^{(\ell)} & \rightarrow &\, e^{i q_\ell \alpha_x} \phi_{x}^{(\ell)}\,, \\
\theta_{x,\mu} & \rightarrow &\, \theta_{x,\mu} + \alpha_x - \alpha_{x+\hat \mu}\,,
\end{array}
\right.
\label{eq_gauge_tranformation}
\end{align}
where $\alpha_x \in {\mathbb R}$ is a local parameter of a $U(1)$ gauge transformation. The interaction of the scalar fields of different species, $\phi^{(1)}$ and $\phi^{(2)}$, is mediated by the lattice gauge field $\theta$, while a direct coupling of the scalar fields is absent. 

The numerical simulations were performed on a periodic lattice of the size $N_t \times N_s$, where we fixed the temporal extension $N_t = 10$ corresponding to a finite temperature $1/T = a N_t$. We work at finite temperature in order to study the distribution of the local holonomies~\eqref{eq_winding} that are attributed to the effects of the instantons. For most calculations, unless mentioned otherwise, the spatial size of the lattice is $N_s = 512$. It has been chosen to be large enough to mitigate the spatial boundary effects. We used Hybrid Monte Carlo in our numerical simulations.

We studied the expectation value of the Polyakov loop,
\begin{align}
    L_Q(x) = e^{i Q h(x)}\,,
\label{eq_Polyakov_loop}
\end{align}
where 
\begin{align}
    h(x) = \sum_{\tau = 0}^{N_t-1} \theta_\tau(x,\tau)\,,
    \label{eq_holonomy}
\end{align}
is the holonomy defined via the link field $\theta_\tau(x,t)$ that points to the time direction. The loop~\eqref{eq_Polyakov_loop} is closed via the periodic imaginary time direction. 

The Polyakov loop~\eqref{eq_Polyakov_loop} inserts a static particle that carries the electric charge $Q$ with the worldline ${\mathcal C}$. We take below a test particle with the unit electric charge, $Q=1$, and denote $L(x) \equiv L_1(x)$. The correlation of the Polyakov loops,
\begin{align}
    \label{eq:PolykovCorr}
    \langle L(x) L^{\dagger}(x+R) \rangle \sim e^{- N_t V(R)}\,,
\end{align}
gives us a static free energy of the pair that we associate, up to an additive contribution, with the potential $V(R)$ between the test charges. All quantities are presented, unless mentioned otherwise, in the units of the lattice spacing $a$.

To locate the position of the pseudo‑critical transition points, we calculate the susceptibilities of the scalar condensate and the Polyakov loop:
\begin{align}
\mathrm{Var}(\mathcal{O}) 
= \langle \mathcal{O}^2 \rangle - \langle \mathcal{O} \rangle^2\,,
\qquad
\mathcal{O}_\ell = \frac{1}{V} \sum_x |\phi^{(\ell)}(x)|^2\,,
\qquad
\mathcal{O} = \frac{1}{V} \sum_x L(x)\,,
\label{eq_susceptibility}
\end{align}
as well as the non-renormalized values of the scalar condensates: 
\begin{align}
	\langle |\phi^{(\ell)}|^2 \rangle = \left\langle \frac{1}{V} \sum_x |\phi^{(\ell)}(x)|^2 \right\rangle\,.
    \label{eq_condensate}
\end{align}

The two-point connected correlation functions of the scalar fields $\phi^{(\ell)}$ drop down exponentially in the limit of the large timelike separation of the fields:
\begin{align}
    \left\langle \big|\phi^{(\ell)}(0)\big|^2 \cdot \big|\phi^{(\ell)}(\tau)\big|^2 \right \rangle -  
    \left\langle \big|\phi^{(\ell)}(0)\big|^2 \right \rangle^2 
    \sim e^{- m_\ell \tau}\,.
\label{eq_phi_correlation}
\end{align}
In the condensed regime of the model with $\langle \phi^{(\ell)} \rangle \neq 0$, the mass parameters $m_\ell$ in the exponential factors correspond to the masses of the scalar excitations $\delta \phi^{(\ell)}$ that propagate over the appropriate scalar condensate, $\phi^{(\ell)} (x) = \langle \phi^{(\ell)} \rangle + \delta\phi^{(\ell)} (x)$. In the absence of the condensates~\eqref{eq_condensate}, the fitted scalar-channel masses $m_\ell$ are the double masses of the corresponding scalar fields.

\section{Phase structure}
\label{sec_phase_structure}

\subsection{One scalar field}

Although the phase diagram of the $1+1$ dimensional model with a single ($N=1$) scalar field and a non-compact gauge field is known~\cite{Chanda2022, Chanda2024}, we perform a simple study of its phase diagram to further compare the results with a two-scalar model. In both models, we take a single value of the gauge coupling $\beta = 0.8$ and the fixed value of the quartic coupling $\lambda = 0.1$. We vary the charge(s) of the scalar field(s). In a model with a single scalar, the charge $q$ can be absorbed into the gauge coupling, $\beta \to \beta/q^2 $, by rescaling the non-compact gauge field, $\theta \to \theta/q$. For the reasons of future convenience, we keep the gauge coupling $\beta$ unrescaled. 

\begin{figure}[!htb]
    \centering
    \includegraphics[width=0.31\linewidth]{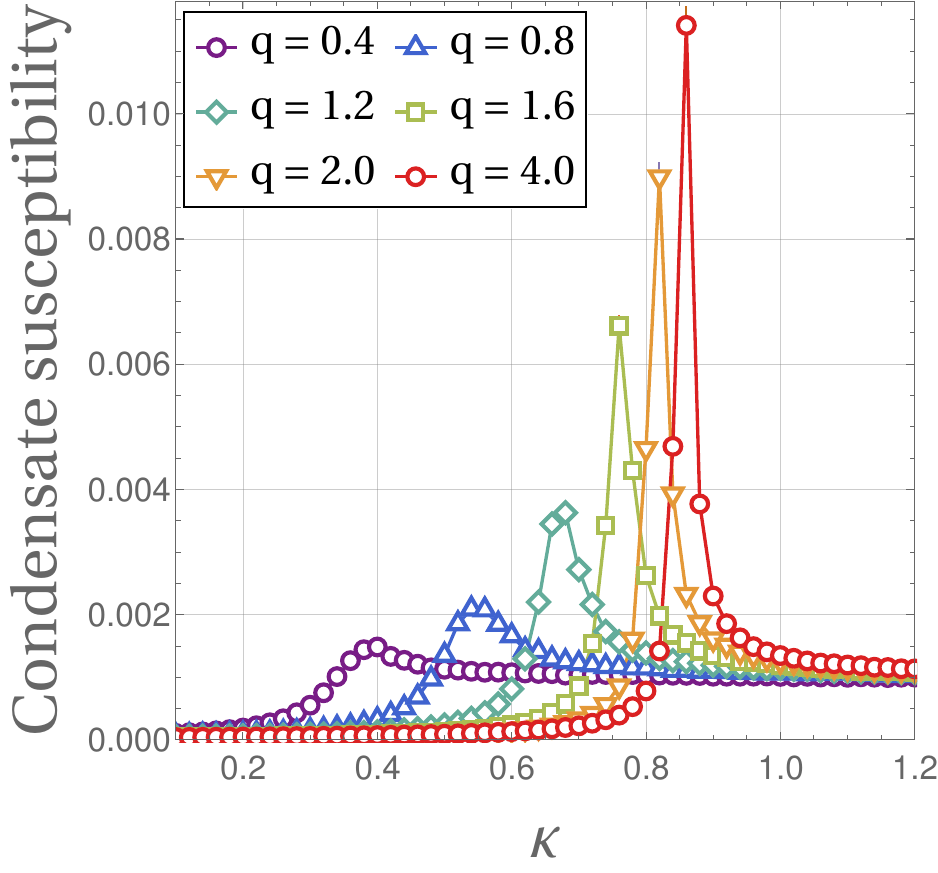}
    \includegraphics[width=0.3\linewidth]{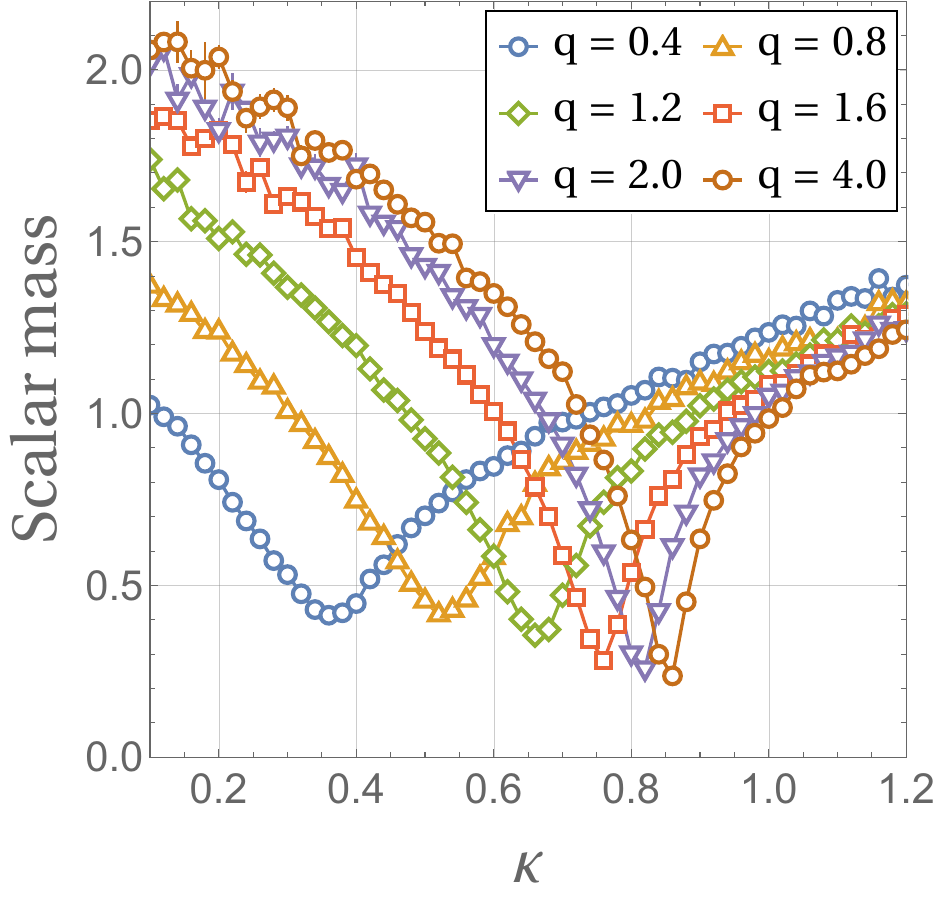}
    \includegraphics[width=0.31\linewidth]{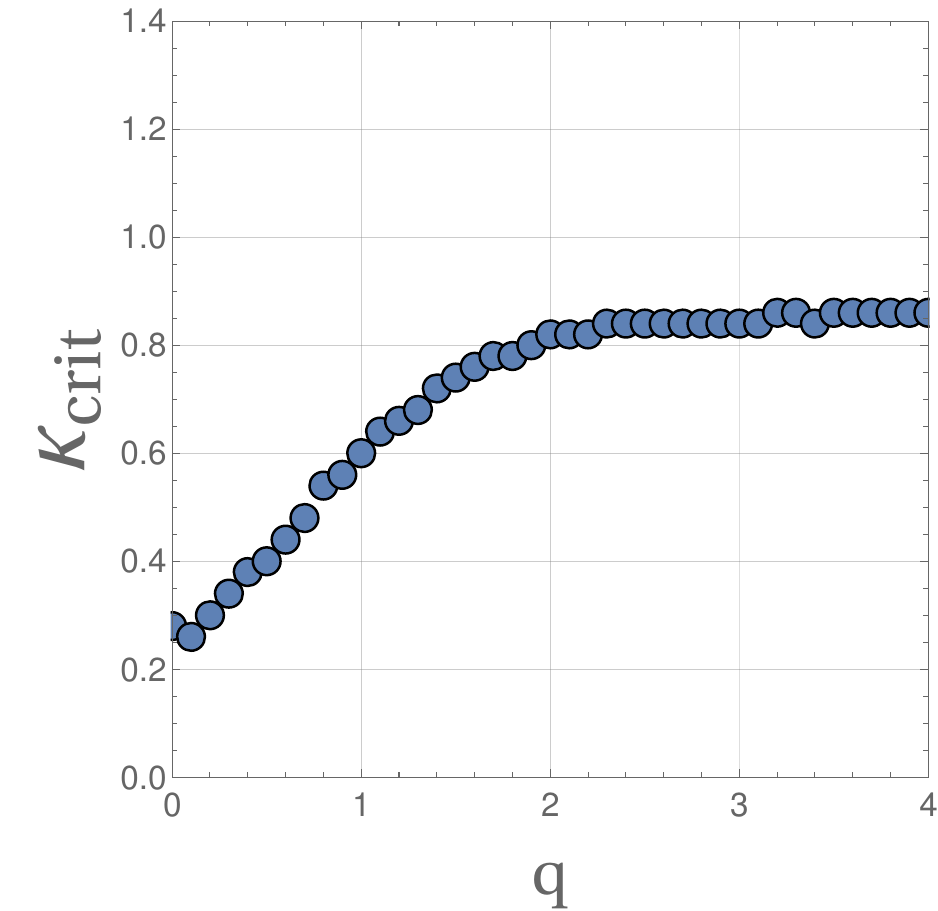} 
    \caption{The Abelian lattice model with a single scalar field at the gauge parameter $\beta = 0.8$ and the quartic couplings $\lambda = 0.1$. 
    (left) The susceptibility of the scalar condensate~\eqref{eq_susceptibility}, 
    (middle) the scalar mass parameter $m$ that governs the long-distance behavior of the two-point function of the scalar field~\eqref{eq_phi_correlation} and 
    (right) the phase diagram as a function of the hopping parameter~$\kappa$ the charge of the scalar field~$q$.}
    \label{fig_one_scalar}
\end{figure}

In Fig.~\ref{fig_one_scalar} we show the susceptibility of the scalar condensate~\eqref{eq_susceptibility}, the scalar mass parameter $m$ associated with the long-distance behavior of the two-point scalar function~\eqref{eq_phi_correlation} and the phase diagram of the model. The susceptibilities exhibit peaks at the pseudo-critical transition points where the mass exhibits its minima. Being consistent with the presence of a single broken phase, the mass does not vanish at the transition. The single condensate takes lower (larger) values at the smaller (higher) value of the parameter $\kappa$, consistent with the Coulomb-like and Higgs-like regions in the phase diagram. Here the distinction between these regions has a rather qualitative sense since these regions correspond to a single phase. In this article, we are not interested in a detailed study of the nature of the (phase) transition line(s) of the appropriate phase diagram(s).

\subsection{Two scalar fields}

For two dynamical complex scalar fields, at least four different regions of the phase diagram are possible. One has a single Coulomb-like regime (``A'') where both scalar fields have relatively low expectation values  corresponding to a ``not condensed'' region. Three other regions correspond to the only field $\phi_1$ condensed (``B''), the only field $\phi_2$ condensed (``C'') or both fields $\phi_1$ and $\phi_2$ condensed (``D'').

\begin{figure}[!htb]
    \centering 
    \includegraphics[width=0.358\linewidth]{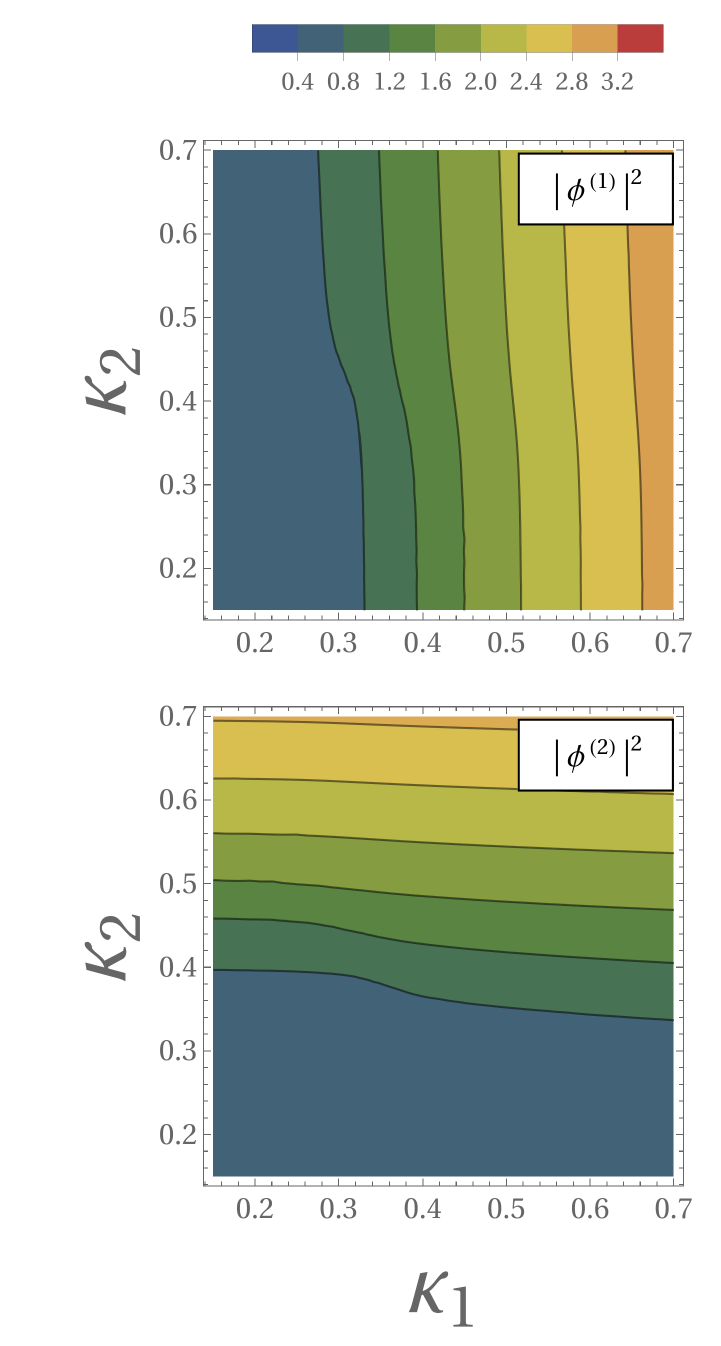}
    \includegraphics[width=0.312\linewidth]{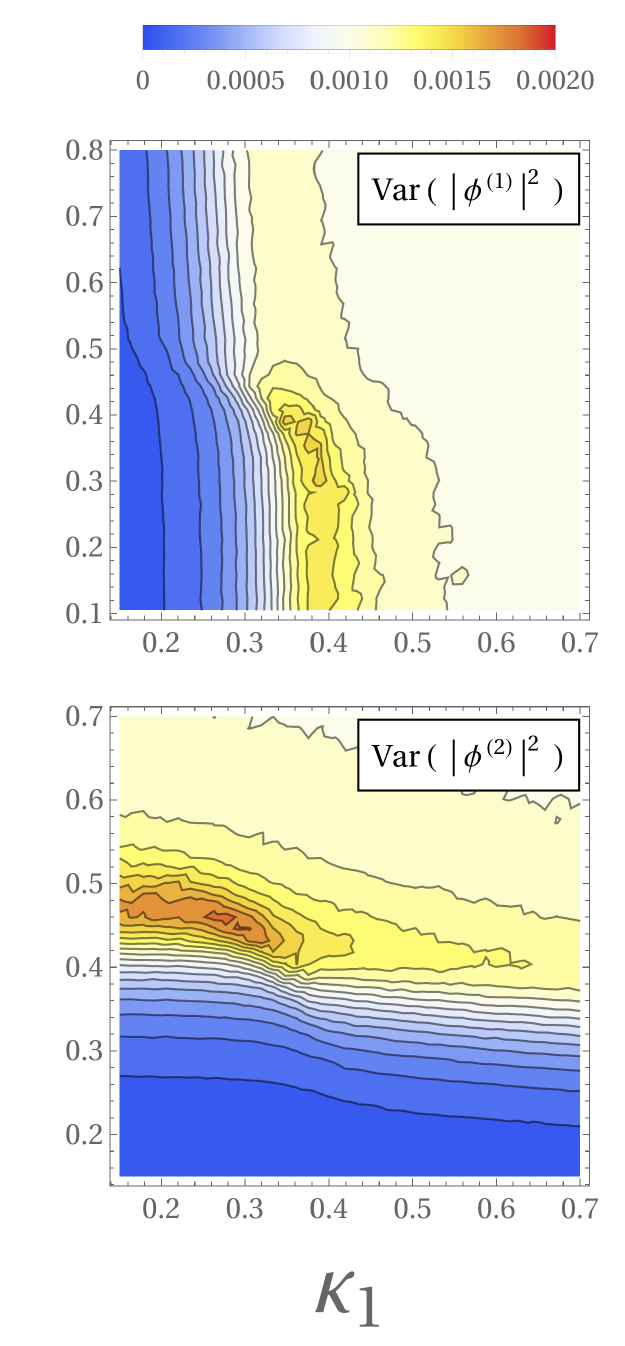}
    \includegraphics[width=0.312\linewidth]{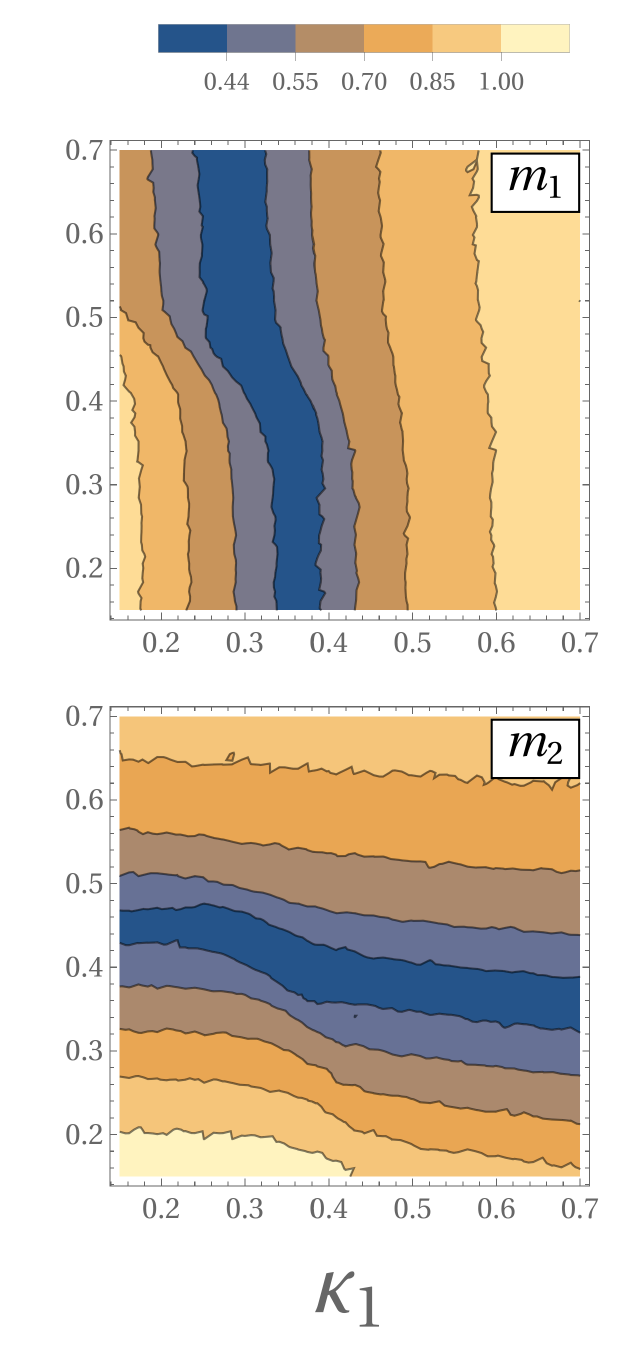}
    \caption{The Abelian lattice model with two scalar fields at the gauge parameter $\beta = 0.8$, the quartic couplings $\lambda_1 = \lambda_2 = 0.1$, and the fixed charges of the scalar fields, $q_1 = 0.4$ and $q_2 = 0.6$. We show (left) the scalar condensate~\eqref{eq_condensate}, (middle) the susceptibility of the scalar condensate~\eqref{eq_susceptibility}, and (right) the scalar mass parameter $m$ from the two-point function of the scalar field~\eqref{eq_phi_correlation} for the fields (top) $\phi_1$ and (bottom) $\phi_2$.}
    \label{fig_two_scalars}
\end{figure}

In Fig.~\ref{fig_two_scalars} we show the condensate of the scalar fields (the left column), their susceptibilities (the middle column), and corresponding fitted scalar-channel masses (the right column) in the plane of couplings $\kappa_1$ and $\kappa_2$. The figure shows the results at the gauge parameter $\beta = 0.8$, the quartic couplings $\lambda_1 = \lambda_2 = 0.1$, and the fixed charges of the scalar fields, $q_1 = 0.4$ and $q_2 = 0.6$.

\begin{figure}[!htb]
    \centering     \includegraphics[width=0.5\linewidth]{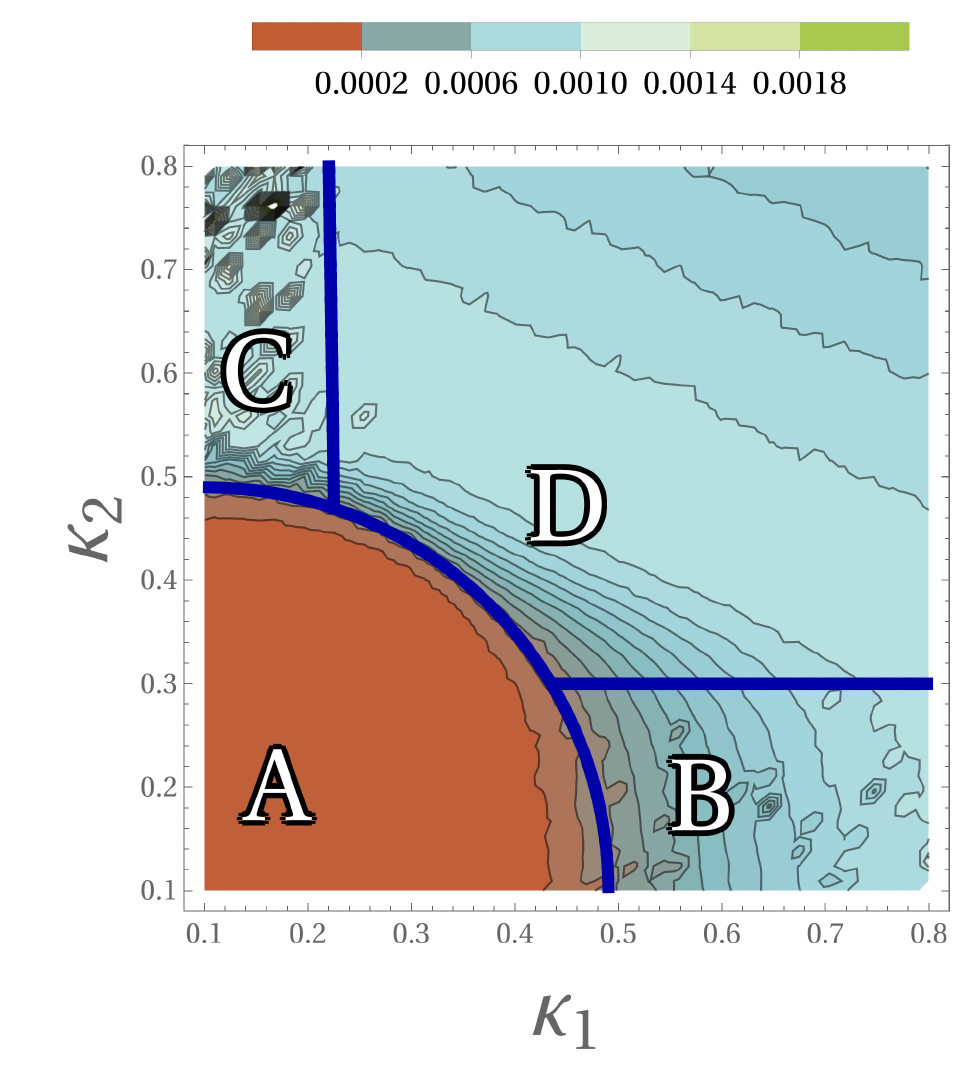}
\caption{The schematic phase diagram of the two-scalar model for the same set of parameters as in Fig.~\ref{fig_two_scalars} superimposed on the susceptibility of the Polyakov loop~\eqref{eq_susceptibility}.}
\label{fig_phase_diagram}
\end{figure}

For the scalar condensates, their low values in the Coulomb-like regions are naturally correlated with the low susceptibilities of the corresponding scalar field. The regions near transition between the phases are marked by higher susceptibilities of the scalar field. In the transition regions, the fluctuations of the corresponding fields are enhanced as the system crosses from the Coulomb-like region to the Higgs-like region. In addition, the masses of the scalar fields exhibit the valley-type structure in the $(\kappa_1,\kappa_2)$ plane. The overlap of these transitions, forming a characteristic $\chi$-like curve of the crossed transition lines~\cite{Chernodub:2005ts, Bock:2007vx}, gives us the phase diagram shown in Fig.~\ref{fig_phase_diagram} along with the susceptibility of the Polyakov loop~\eqref{eq_susceptibility}.

\section{Phase windings}
\label{sec_phase_windings}

Let us consider two scalar fields, $\phi_\ell = \rho_\ell e^{i\theta_\ell}$, with the amplitudes $\rho_\ell$ and the phases $\theta_\ell$ for $\ell = 1,2$. These fields carry the electric charges 
\begin{align}
    q_\ell = n_\ell q_*\,,
\label{eq_q_star}
\end{align}
that are proportional to a single charge $q_*$ with coprime positive integers $n_1$ and $n_2$. This relation is the definition of the common charge $q_*$ for the two dynamical charges $q_1$ and $q_2$, whose ratio $q_1/q_2 = n_1/n_2$ is a rational number. 

The system has both charged and neutral modes. The relative phase of the fields, $\vartheta = n_2 \theta_1 - n_1 \theta_2$, corresponds to an electrically neutral object. Indeed, the gauge transformation acts on the phases of the individual fields as $\theta_\ell \to \theta_\ell + q_\ell \alpha$, Eq.~\eqref{eq_gauge_tranformation}, implying that the relative phase is insensitive to the gauge transformations, $\vartheta \to \vartheta$. 

The distinction between charged and neutral vortex modes is familiar from multicomponent London models~\cite{Smiseth2005}. The $1+1$ dimensional model possesses instanton configurations that are the analogues of the vortices in the low dimension. In a two-gap superconductor described by the two-scalar model~\eqref{eq_L_two_scalars}, the energy of the vortex depends on the winding of each scalar component. For example, a vortex winding in only one of two equally charged condensates carries a stiffness-dependent fraction of the flux quantum and induces a long-range relative-phase current~\cite{babaev2002vortices} that increases the action of the vortex and, correspondingly, suppresses the weight with which the vortices enter the thermodynamic partition function. 

Consider an isolated vortex instanton on the Euclidean two-dimensional plane, with both scalar amplitudes, $\rho_1$ and $\rho_2$, approaching nonzero constants far from the instanton core. A nonzero asymptotic circulation of $\mathrm{d} \theta_\ell - q_\ell A \neq 0$, that enters the kinetic terms of the Lagrangian~\eqref{eq_L_two_scalars}, leads to a logarithmically divergent gradient action in spatial infinity. Possessing a finite action and, therefore, a finite statistical weight of the vortex requires
\begin{align}
    q_\ell\Phi=2\pi k_\ell\,,
    \qquad\
    k_\ell = \frac{1}{2\pi}\oint \mathrm{d}\theta_\ell\in\mathbb{Z}\,,
    \qquad\
    \Phi = \int \mathrm{d}^2x\,F_{01}\,.
    \label{eq_consistency} 
\end{align}
Here $k_\ell$ is the winding number of the $\ell$'th field and $\Phi$ is the magnetic flux carried by the vortex~\eqref{eq_winding}. 

The condition of the finite instanton action corresponds to the finiteness of the asymptotic gradient energy per instanton in a similarity with the vortex energy in a mixture of condensates with unequal charges~\cite{garaud2014topological}. Since $n_1$ and $n_2$ are coprime integer numbers, the allowed joint windings and fluxes of a finite-action instanton are constrained to be as follows:
\begin{align}
    (k_1,k_2)=m(n_1,n_2)\,,
    \qquad\
    \Phi=\frac{2\pi m}{q_*}\,,
    \qquad\ 
    m\in\mathbb{Z}\,,
    \label{eq_allows_sectors}
\end{align}
where $q_*$ is defined in Eq.~\eqref{eq_q_star}. 

For example, for the dynamical charges $q_1 = 0.4$ and $q_2 = 0.6$, the charge ratio is $q_1/q_2 = 2/3$, implying $n_1 = 2$ and $n_2 = 3$ for two coprime integers and $q_* = 0.2$ for the common base charge~\eqref{eq_q_star}. Thus, according to the finiteness condition~\eqref{eq_allows_sectors}, the smallest positive-flux sector has total winding $(k_1, k_2) = (2, 3)$ with $m=1$ and the allowed flux $\Phi = 10 \pi$.

The presence of such instantons affects the potential between the test charges and generates, for appropriate dynamical charges, the asymptotic string tension~\eqref{eq_sigma_Q}. In our work, we aim to find the presence of the instantons and reveal the validity of the semi-classical arguments that led us to Eqs.~\eqref{eq_winding}, \eqref{eq_q_star} and \eqref{eq_allows_sectors}. Instead of working with the closed contours in ${\mathbb{R}}^2$ spacetimes, we consider the finite-temperature theory with the compactified imaginary-time direction, ${\mathbb{R}} \times {\mathbb{S}}$, and study the signatures of the instantons in the holonomy~\eqref{eq_holonomy}.

Let us now rewrite Eqs.~\eqref{eq_Wilson_loop} and \eqref{eq_winding} in the lattice language. On the lattice, the real-valued temporal holonomy is given in Eq.~\eqref{eq_holonomy}. A simultaneous shift of all temporal links $\theta_\tau(x,t)$ on one time slice by the same amount, 
\begin{align}
    \theta_\tau \to \theta_\tau + \frac{2\pi}{q_*}\,,	
    \label{eq_residual_Z}
\end{align}
affects neither the gauge field action~\eqref{eq_S_gauge} nor the kinetic term of the scalar field~\eqref{eq_S_kinetic}. Therefore, the transformation~\eqref{eq_residual_Z} generates the residual electric $\mathbb{Z}$ symmetry of the noncompact theory~\cite{Sulejmanpasic2019}. Its action on the holonomy and on a Polyakov loop~\eqref{eq_Polyakov_loop} of probe charge $Q$ is
\begin{align}
    L_Q(x) \equiv e^{i Q h(x)} \to e^{2\pi iQ/q_*} L_Q(x)\,.
\end{align}

The same charge unit determines which external charges can be screened by the dynamical scalars since $q_1 {\mathbb Z} + q_2 {\mathbb Z} = q_* {\mathbb Z}$. For instance, a probe of charge $Q \equiv q_* = q_2 - q_1$ can be screened by a particle of the first scalar and an antiparticle of the second scalar. Or, for our example, $q_1 = 0.4$ and $q_2 = 0.6$, an integer probe $Q = 1$ is screened by a $\phi_1$ antiparticle and a $\phi_2$ antiparticle. 

\begin{figure}
    \centering
    \includegraphics[width=\linewidth]{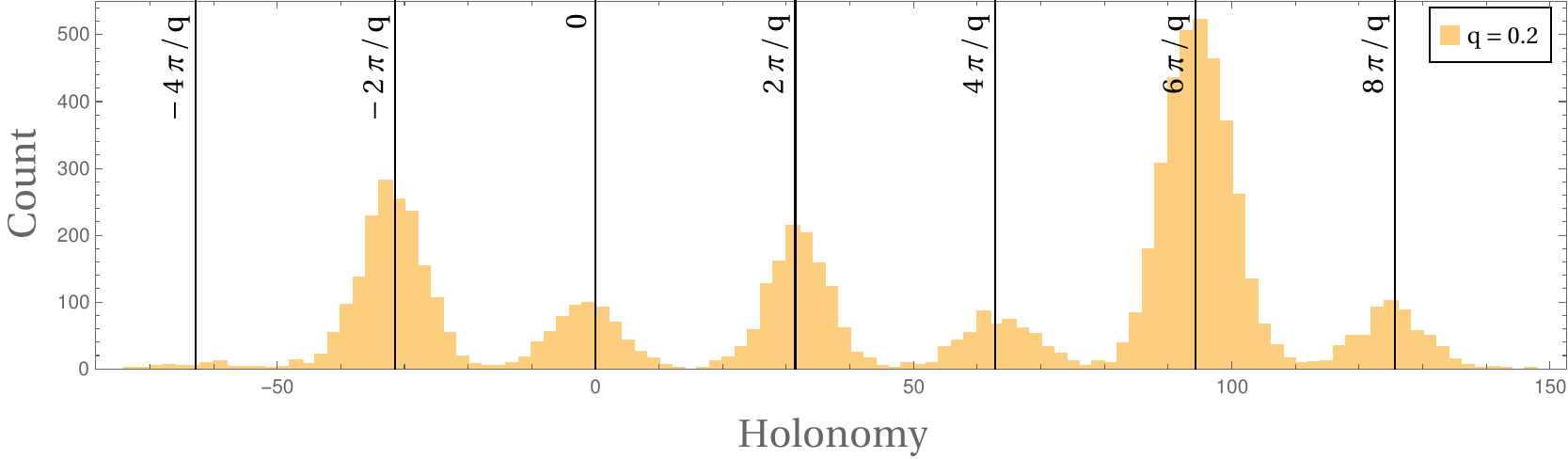}
    \caption{The Abelian lattice model with one scalar field: The distribution of the holonomy~\eqref{eq_holonomy} for a set of Monte Carlo configurations with the random steps of the Markov chain for the gauge parameter $\beta = 0.8$, the quartic couplings $\lambda = 0.1$ and the charge $q = 0.2$ of the scalar field. The quadratic scalar coupling was chosen to be in the vicinity of the pseudocritical line $\kappa = 0.34$ in accordance with the phase diagram of Fig.~\ref{fig_one_scalar}. We used the spatial size $N_s = 8192$ for this plot.}
    \label{fig_holonomy_one_field}
\end{figure}

The distributions of the temporal holonomy in the lattice configuration ensembles should contain signatures of vortices. The numerical sampling of distinct topological (instanton-connected) sectors is facilitated by the enhanced fluctuations near the transitions between Coulomb-like and Higgs-like regions. Therefore, we examine the holonomy histograms at selected points near the transition in the one-scalar model (with the phase diagram given in Fig.~\ref{fig_one_scalar}) and at three representative points in the transition region of the two-scalar model (with the phase diagram given in Fig.~\ref{fig_phase_diagram}). The difference between the real temporal holonomies at two spatial positions equals the gauge flux through the strip bounded by the two temporal loops. The difference in the holonomy should therefore be dominated by a contribution of a vortex instanton localized within the region bound by two loops.  In the rest of this section we look for signatures of vortex instantons by comparing the observed peak spacings with the flux quanta permitted by the scalar winding conditions in each model.

In Fig.~\ref{fig_holonomy_one_field}, the distribution of the holonomy~$h$ is shown for the one-scalar model with the dynamical charge $q = 0.2$. The instanton-connected transition sectors are clearly seen as peaks of the holonomy distributions centered at the discrete values $h = 2 \pi m/q$ with $m \in {\mathbb{Z}}$. This expected result serves as a benchmark test of our numerical calculations.

In the two-Higgs model, three transition segments adjacent to the Coulomb-like region ``$A$'' in the phase diagram of Fig.~\ref{fig_phase_diagram} can be distinguished by the field(s) developing Higgs-like behavior. Along the transition line $A \to B$, the dynamics is dominated by the field $\phi_1$, while along $A \to C$ the dominant contribution to the fluctuations is given by the field $\phi_2$. Along the transition $A \to D$, both fields develop Higgs-like behavior. To probe the temporal holonomy in these three regimes, we select the representative points $(\kappa_1,\kappa_2) = (0.50,0.20)$, $(0.10,0.51)$, and $(0.36,0.38)$ on the segments $A\to B$, $A\to C$, and $A\to D$, respectively.

\begin{table}[tbp]
    \centering
    \begin{tabular}{clcl}
        \hline
        Segment$\quad$ & Scalar response & $(\kappa_1,\kappa_2)$ & Expected peak spacing \\
        \hline
        $A\to B\quad$ & $\phi_1$ dominates
               & $(0.50,0.20)$ & ~$2\pi/q_1 = 5\pi$~ \\
        $A\to C\quad$ & $\phi_2$ dominates
               & $(0.10,0.51)$ & ~$2\pi/q_2 = 10\pi/3$~ \\
        $A\to D\quad$ & $\phi_1$ and $\phi_2$ contribute
               & $(0.36,0.38)$ & ~$2\pi/q_* = 10\pi$~ \\
        \hline
    \end{tabular}
\caption{Representative coupling pairs at the pseudocritical regions and expected spacings of adjacent peaks of the temporal holonomy~\eqref{eq_holonomy} for the three transition segments in the phase diagram of the two-Higgs model shown in Fig.~\ref{fig_phase_diagram}.}
    \label{tbl:two_higgs_holonomy}
\end{table}

\begin{figure}[!htb]
    \centering
    \includegraphics[width=\linewidth]{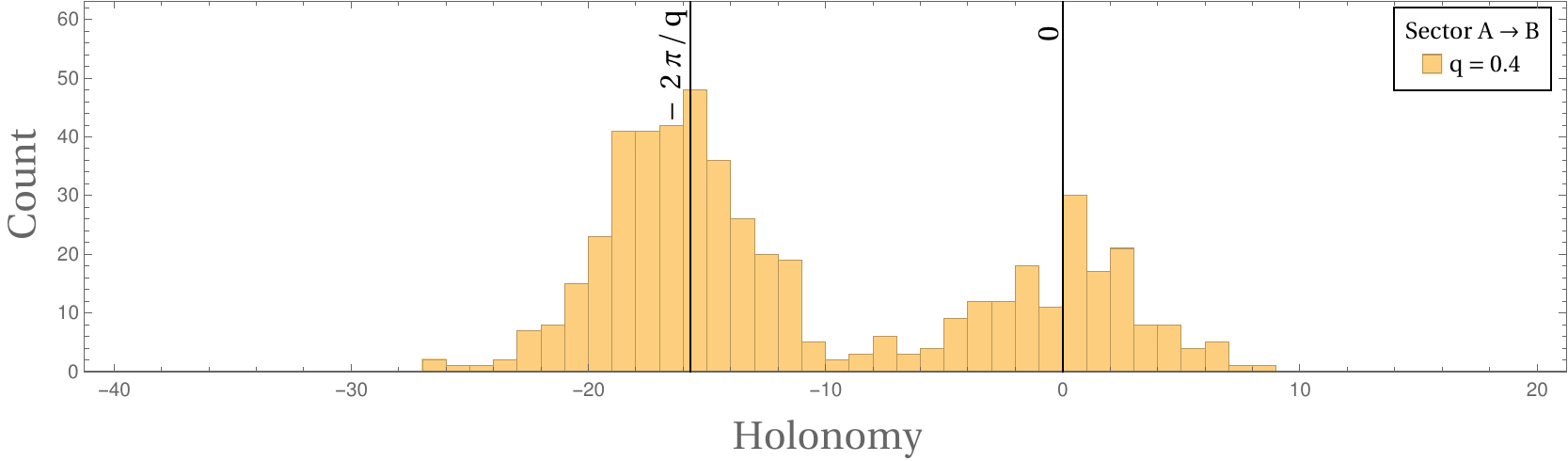}\\[3mm]
    \includegraphics[width=\linewidth]{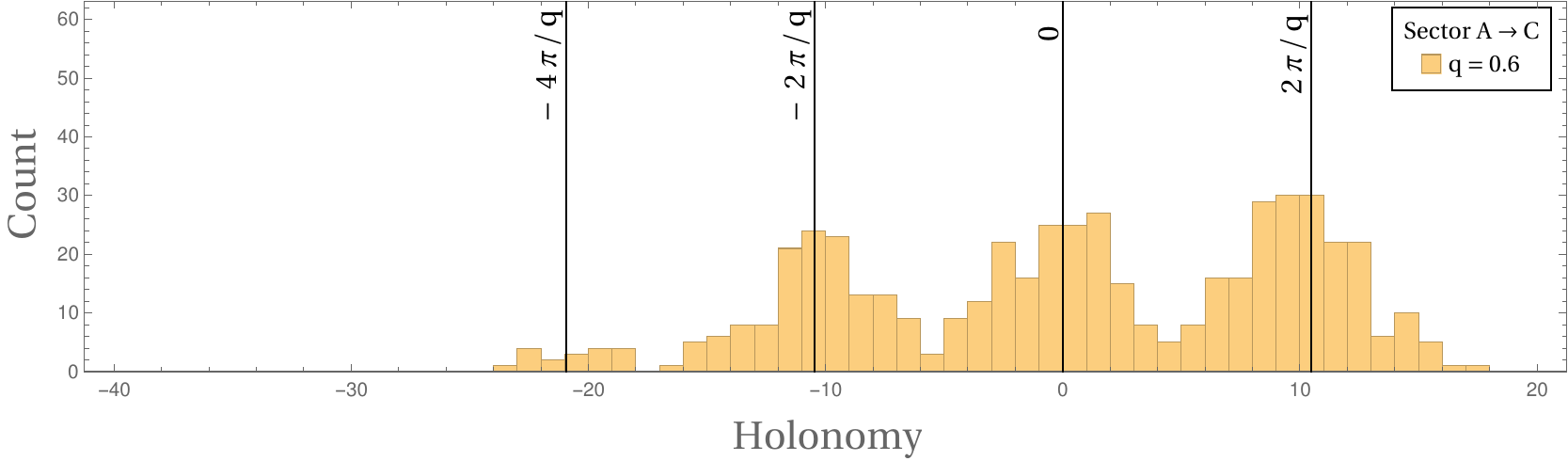}\\[3mm]
    \includegraphics[width=\linewidth]{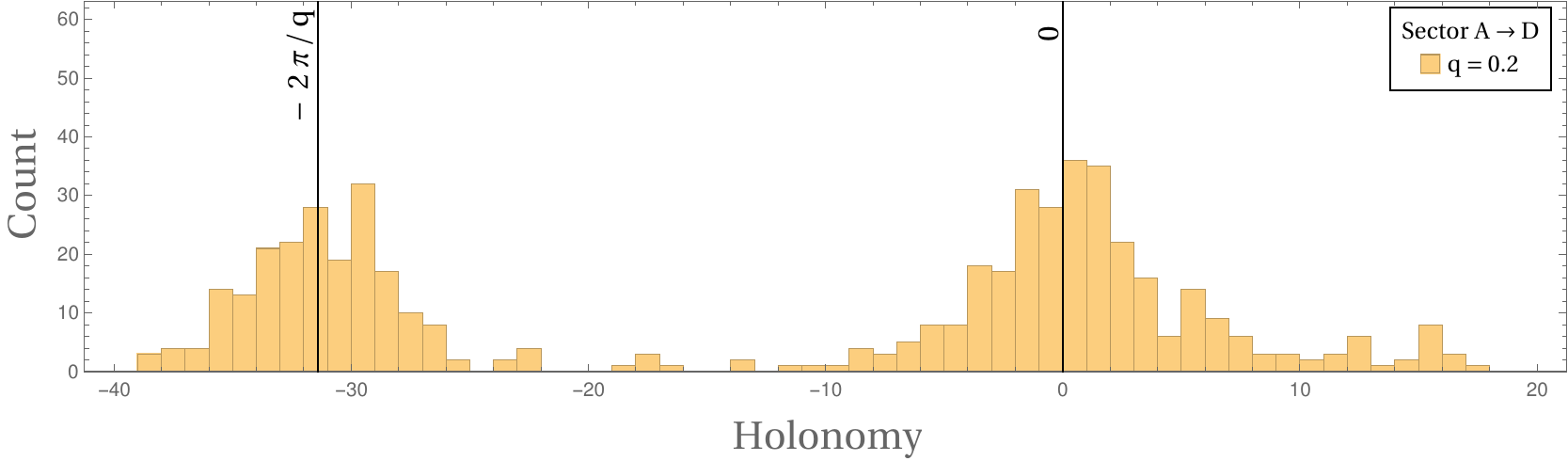}
    \caption{The Abelian lattice model with two scalar fields: The distribution of the holonomy~\eqref{eq_holonomy} for a set of Monte Carlo configurations with the random steps of the Markov chain. The results are shown for the gauge parameter $\beta = 0.8$, the quartic couplings $\lambda_1 = \lambda_2 = 0.1$, and the fixed charges of the scalar fields, $q_1 = 0.4$ and $q_2 = 0.6$. The plots correspond to the points of the phase diagram in the vicinity of the three representative transitions with the condensation of (top) $\phi_1$, (middle) $\phi_2$ and (bottom) simultaneous condensation of $\phi_1$ and $\phi_2$. The peaks correspond to the instanton winding numbers, governed by the charges $q_1 = 0.4$, $q_2 = 0.6$ and $q_*(q_1,q_2) = 0.2$.}
    \label{fig_holonomy_two_fields}
\end{figure}

The corresponding holonomy histograms are shown in Fig.~\ref{fig_holonomy_two_fields}. 
If one field dominates the vortex dynamics, then the corresponding single-field flux quantum, $2 \pi/q_\ell$, provides a major contribution to the spacing between the peaks in the holonomy. For the one-Higgs-dominated transitions, we thus expect spacings close to the period $2\pi/q_1=5\pi$ along the transition $A\to B$ and the period $2\pi/q_2=10\pi/3$ along the transition path $A \to C$. These peaks are indeed visible in the top and the middle plots of Fig.~\ref{fig_holonomy_two_fields}.

Along the transition path $A \to D$, the model experiences the simultaneous condensation of both scalar fields. Consequently, both fields contribute to the finite-action instantons that should possess now quantized holonomies according to conditions~\eqref{eq_q_star}, \eqref{eq_consistency} and \eqref{eq_allows_sectors}. For our choice of charges, the common base charge is $q_* \equiv q_*(q_1,q_2) = 0.2$ implying the quantized peak spacing $2\pi/q_* = 10 \pi$. This separation is indeed confirmed by the bottom plot in Fig.~\ref{fig_holonomy_two_fields}. The quantization of holonomies is summarized in Table~\ref{tbl:two_higgs_holonomy}.

Thus, the vortex instanton transitions leave a clear imprint on the holonomy distributions, which opens the door for calculation of more complicated observables, including the asymptotic string tension in multi-scalar models.

\section{Conclusions}

We used hybrid Monte Carlo simulations to study the finite-temperature regimes of the $(1+1)$ dimensional noncompact lattice Abelian Higgs model with one and two complex scalar fields. We have identified the presence of instantons in the distribution of the temporal holonomy in the pseudocritical regions characterized by enhanced field fluctuations. In the model with one charge-$q$ scalar field, the peaks are spaced with the expected flux length $2\pi/q$. In the two-scalar model, the observed peak spacings are consistent with $2\pi/q_\ell$ spacing in the pseudocritical regions where the single scalar field $\phi^{(\ell)}$ with the charge $q_\ell$ exhibits condensation. In the region where both charges experience condensation, the peak spacing $2\pi/q_*$ is determined by the common base charge $q_* = q_*(q_1,q_2)$. These observations motivate further work on how vortex instantons contribute to the phase structure and charge screening in multi-scalar models.

\section*{Acknowledgements}
The work of M.~N.~C. has been supported by the French National Agency for Research (ANR) within the project PROCURPHY ANR-23-CE300051-02. N.~V.~G., V.~A.~G. and A.~V.~M. was supported by Grant No. FZNS-2024-0002 of the Ministry of Science and Higher Education of Russia. A.V.M. thanks the Institut Dennis Poisson (Tours, France) for the kind hospitality and acknowledges the support of the Le Studium (Orl\'eans, France) research professorship.
The numerical simulations were performed at the computing cluster of Far Eastern Federal University (Vostok-1), the equipment of Shared Resource Center ``Far Eastern Computing Resource'' IACP FEB RAS~\cite{IACPurl} and at computing resources of the Federal collective usage center Complex for Simulation and Data Processing for Mega-science Facilities at NRC ``Kurchatov Institute''~\cite{NRCKIurl}.

\bibliography{bibliography}
\end{document}